\documentclass[sigplan,nonacm]{acmart}

\usepackage{enumitem}
\usepackage{comment}
\usepackage{subcaption}
\usepackage{placeins}

\providecommand{\noopsort}[1]{}

\hypersetup{pdfauthor={Runzhuo Gan and Yuedong Xu}}

\begin{document}

\title{Layer-first Prefix KV Cache Loading for Low-latency Inference on Huawei CloudMatrix}

\author{Runzhuo Gan\textsuperscript{1} \qquad Yuedong Xu\textsuperscript{2}}
\affiliation{%
  \institution{\vspace{12pt}\textsuperscript{1}University of Electronic Science and Technology of China \quad \textsuperscript{2}Fudan University}
  \country{}
}
\renewcommand{\shortauthors}{Gan and Xu}

\begin{abstract}
KV cache management is critical for efficient LLM serving, enabling computational reduction and request-level reuse in autoregressive decoding. However, as context lengths and model sizes increase, host-to-device KV cache transfer has emerged as a latency-critical bottleneck. Conventional systems adopt token-first layout optimized for bulk RDMA transfers in scale-out networks, requiring all layers to arrive before inference can begin, substantially increasing time-to-first-token (TTFT). We address this limitation by exploiting the high-bandwidth UnifiedBus (UB) interconnects available in scale-up architectures like Huawei CloudMatrix384. We propose two key methods: redesigning KV cache into a layer-first layout to enable independent fetching of each layer, and replacing bulk SDMA transfers with fine-grained AIV load/store operations, which provide significantly lower latency for small transfers. This design enables efficient prefetching of early-layer KV data while overlapping subsequent layer transfers with computation. Evaluated on an 8-NPU CloudMatrix instance serving Qwen3-32B with a 6,912-token prefix, our approach reduces P50 warm-start TTFT by 11.4\% compared to conventional bulk SDMA, demonstrating the effectiveness of co-designing cache layouts and transfer mechanisms for scale-up LLM serving architectures.
\end{abstract}

\maketitle
\footnotetext[1]{This is a preliminary report based on research conducted during a summer internship at Shenzhen Loop Area Institute. Email: ydxu{@}fudan.edu.cn}

\section{Introduction}
\label{sec:intro}

Long-context requests make prefill a dominant source of computation and
latency in large language model (LLM) serving, while shared prefixes make much
of this work redundant across requests~\cite{promptcache,sglang,preble,kvcachewild,impress}. Prefix KV-cache reuse avoids
recomputing matched prompt tokens by reusing their previously generated
key--value (KV) states~\cite{cachegen}. Mooncake, the KVCache-centric serving system behind
Kimi, stores reusable KV caches primarily in CPU memory and makes them
available to decode instances~\cite{mooncake}. This design eliminates
redundant prefill computation but shifts the critical path to data movement:
before decoding can consume a cached prefix, its KV states must be transferred
from CPU memory to NPU high-bandwidth memory (HBM). As context lengths and
model sizes grow, this CPU-to-NPU KV-cache transfer becomes increasingly
latency-critical and can dominate time to first token (TTFT), the latency most
immediately perceived by users~\cite{cachegen,mooncake,neo}. Efficient KV-cache transfer is therefore
essential for translating prefix reuse into lower end-to-end serving latency.

Conventional disaggregated serving systems move KV caches over scale-out RDMA
networks~\cite{mooncake}. Because each RDMA operation incurs fixed setup and completion
overhead, these systems favor large, contiguous transfers that amortize this
cost and approach peak link bandwidth. This transfer
objective naturally leads to a token-first layout: for each token block, the
K/V states of all transformer layers are allocated in a contiguous memory 
space~\cite{superinfer}, allowing the prefix
cache to be issued as one or a few bulk transfers. Such a design is well
matched to conventional networks, but its limitation appears at the decode instance. 
Although model execution consumes the KV cache layer by layer and needs only Layer~0 to start,
the bulk-loading path waits until the all-layer cache is resident in NPU HBM.
The entire transfer therefore remains on the TTFT critical path and delays
first-layer execution.

\begin{figure}[H]
  \centering
  \includegraphics[width=\columnwidth]{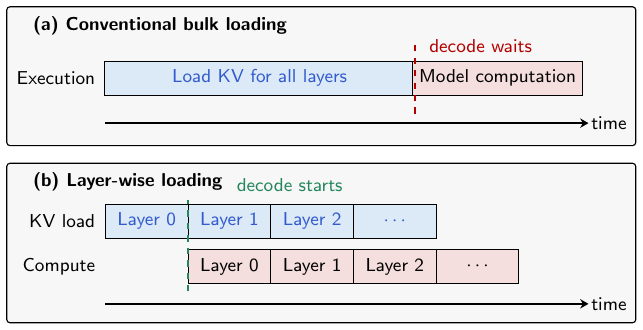}
  \caption{Conventional bulk loading vs. layer-wise loading.}
  \Description{Conventional loading transfers all KV-cache layers before
  computation, while layer-wise loading starts Layer 0 computation and
  overlaps it with transfers of later layers.}
  \label{fig:layerwise-aiv-overview}
\end{figure}

CloudMatrix384 changes this design rationale by revolutionizing the intra-machine architecture. CPU and NPU within its scale-up
domain are connected by a non-blocking, ultra-high-bandwidth, low-latency Unified
Bus (UB) fabric that supports direct access to pooled CPU and NPU memory
resources~\cite{cloudmatrix}. Compared with scale-out RDMA, this scale-up
memory path lowers the cost of fine-grained CPU-to-NPU access, making
layer-wise KV-cache loading practical. Decoding therefore needs to wait only
for the KV cache of Layer~0. The KV cache of each subsequent layer can be
prefetched while the preceding layer is being computed, overlapping KV-cache
transfer with model computation and reducing the transfer latency exposed to
TTFT. Figure~\ref{fig:layerwise-aiv-overview} contrasts this layer-wise
pipeline with conventional bulk loading.

This opportunity cannot be realized by simply splitting a bulk direct memory access copy (SDMA in Ascend NPU) into
layer-wise transfers. Although each layer becomes available earlier, the split
fragments the same KV-cache volume into many small messages and repeatedly
exposes SDMA submission and synchronization overhead. In particular, the layers corresponding to the prefix tokens are not stored contiguously in CPU memory. Our measurements show that this naive layer-wise SDMA path is slower than bulk SDMA. Layer-wise
scheduling therefore requires a low-overhead fine-grained transfer mechanism;
otherwise, communication bubbles overwhelm the opportunity for
communication--computation overlap.

In this work, we introduce an alternative transfer path based on 
AIV load/store operations. For eligible local Host-to-Device (H2D) transfers, AIV cores directly load small KV-cache slices from CPU memory and store them into NPU HBM, 
bypassing the SDMA engine. Within this path, a lightweight optimization fuses
eligible K/V slices to amortize AIV kernel-launch overhead. However, AIV transfers consume NPU execution and memory-system resources that may contend with concurrent model computation. Increasing the number of AIV blocks can accelerate KV loading but also intensify compute interference. We therefore need to select a contention-aware block count that balances KV-load latency against model-execution efficiency. To emphasize, our design combines a layer-wise KV-cache loading pipeline with an AIV load/store path for fine-grained local host-to-device (H2D) transfers.

Our evaluation confirms that both the fine-grained transfer backend and the
layer-wise pipeline are necessary. Across all 8 evaluated single-message
sizes below 16\,KiB, AIV load/store outperforms SDMA and reaches a peak
1.9$\times$ speedup. For a batch of 36 messages, AIV reaches a peak 13.6$\times$ speedup, 
and its crossover with SDMA occurs near 28\,KiB. 
On a single 8-NPU instance on CloudMatrix384, we measure warm-start TTFT with the prefix KV cache
already resident in host memory. Our optimization reduces P50 warm-start TTFT by 11.4\% compared with
conventional bulk SDMA and by 12.9\% compared with layer-wise SDMA. These results 
demonstrate that AIV load/store significantly accelerates small-message transfers, 
allowing the communication–computation overlap enabled by layer-wise execution 
to translate into end-to-end latency reductions.

\noindent\textbf{Contributions.}
\begin{enumerate}[leftmargin=*,nosep]
  \item \textbf{Bottleneck characterization.}
  We identify fine-grained KV-cache transfer as the key bottleneck in
  layer-wise loading on Huawei CloudMatrix384 and expose the mismatch between
  bulk-transfer-oriented designs and the layer-by-layer execution of LLM inference.
  \item \textbf{System design and implementation.}
  We co-design Mooncake and vLLM-Ascend to replace SDMA with AIV
  load/store operations for fine-grained local H2D KV-cache transfers. We
  extend Mooncake with the AIV transfer path and modify vLLM-Ascend to organize and 
  schedule KV-cache loading by layer, overlapping later-layer transfers with model 
  computation to reduce TTFT.
  \item \textbf{Evaluation.}
  Through microbenchmarks and end-to-end Qwen3-32B experiments on CloudMatrix384, we demonstrate up to
  13.6$\times$ speedup for batched small-message transfers. We reduce
  Mooncake's P50 transfer latency by 45.2\% on a 64-layer workload, where each
  layer contains 64 KV-cache messages and each message size is 16\,KiB. We also
  reduce P50 warm-start TTFT by 11.4\% with a 6,912-token prefix.
\end{enumerate}

\section{Background and Motivation}
\label{sec:background}

This section introduces prefix KV-cache reuse, the SDMA and AIV cores transfer
mechanisms on CloudMatrix384, and the motivation for layer-wise KV-cache
loading.

\subsection{Prefix KV-Cache Reuse}
\label{sec:prefix-reuse}

An autoregressive LLM request begins with a \emph{prefill} pass that processes
all prompt tokens and materializes their keys and values at every transformer
layer~\cite{attention,gpt3,llama}. Subsequent decode steps generate one token at a time and reuse these
KV states for attention~\cite{orca,sarathi}. The KV-cache footprint therefore grows with both prefix
length and layer count, while recomputing a long prefix repeats an expensive
prefill pass~\cite{vllm,infinigen,h2o,loongserve}. If multiple requests share a prefix, its KV states can instead be
cached once and reused without changing model output~\cite{mooncake}.

Mooncake makes such reuse practical at serving scale. It separates prefill and
decode resources and pools underutilized CPU-attached DRAM, with SSD as a
lower tier, into a distributed KV cache~\cite{mooncake}. Mooncake Store divides
KV states into hash-addressed paged blocks, tracks their locations, and exposes
batched operations for moving matched blocks to an inference instance. On a
warm prefix hit, reusable blocks reside in CPU DRAM and must be loaded into the
decode NPU's HBM before attention can consume them.

Conceptually, warm-start latency can be decomposed as
\begin{equation}
  T_{\mathrm{TTFT}} = T_{\mathrm{control}} 
  + T_{\mathrm{KV\ load}}^{\mathrm{exposed}} + T_{\mathrm{compute}}.
  \label{eq:ttft-decomposition}
\end{equation}
Here, $T_{\mathrm{control}}$ includes request scheduling, prefix lookup, and
transfer orchestration; $T_{\mathrm{KV\ load}}^{\mathrm{exposed}}$ is the
portion of CPU-to-NPU KV-cache transfer that cannot be hidden by model
execution; and $T_{\mathrm{compute}}$ is the model computation required to
produce the first token.

Prefix reuse removes repeated prefill computation but not KV-cache loading. 
Reducing the exposed loading term is
therefore essential for turning a cache hit into a responsive first token.
Bulk loading places the all-layer transfer in the exposed
term, whereas layer-wise loading can hide subsequent-layer transfers behind
computation after the first layer arrives.

\subsection{Data Movement on CloudMatrix384}
\label{sec:cloudmatrix-background}

\begin{figure}[H]
  \centering
  \includegraphics[width=0.95\linewidth]{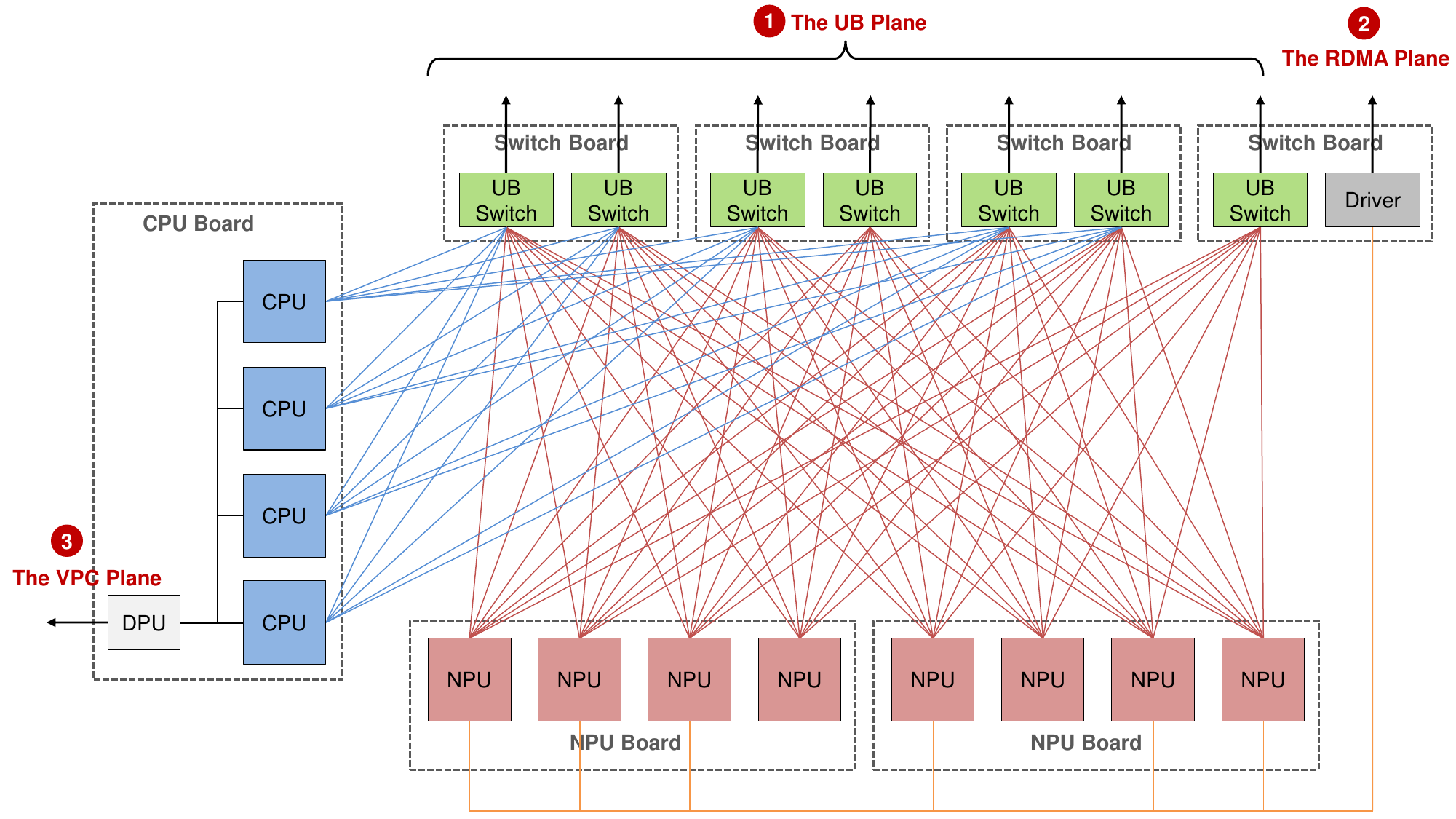}
  \caption{Logical overview of an Ascend 910 node in CloudMatrix384.
  Reproduced from Zuo et al.~\cite{cloudmatrix}, Fig.~4.}
  \Description{An Ascend node containing CPU and NPU boards connected through
  switches on the unified bus plane.}
  \label{fig:cloudmatrix-node}
\end{figure}

CloudMatrix384 is a scale-up superpod containing 384 Ascend 910 NPUs and 192
Kunpeng CPUs connected through UB links~\cite{cloudmatrix}.
As shown in Figure~\ref{fig:cloudmatrix-node}, each node integrates eight NPUs,
four CPUs, and seven UB switches; all
processors attach to the same UB plane. The fabric
provides a globally addressable, non-blocking path to pooled CPU DRAM and NPU
HBM, making local CPU-to-NPU access fundamentally different from transfer over
a conventional scale-out RDMA network.

Ascend NPUs expose two relevant data-movement mechanisms. SDMA uses dedicated
DMA engines and is effective when a few large transfers can amortize submission
cost. AIV cores can instead issue load/store operations, bypassing the SDMA path and its startup overhead for latency-sensitive
small messages. For local H2D access, CPU buffers can be
mapped into the device-visible address space so that an AIV kernel loads their
contents and stores them into NPU HBM. These are the two paths evaluated in
this work.

\FloatBarrier
\subsection{Motivation: Bulk transfer versus Layer-Wise Execution}
\label{sec:motivation}

Mooncake was designed for conventional multi-node GPU clusters, where its
transfer engine moves paged KV blocks over scale-out RDMA. Because each
transfer incurs a fixed startup cost, Mooncake chooses its token-block
granularity according to model size and the efficient network transmission
size~\cite{mooncake}. Its token-first layout follows the same principle by
placing a token block's K/V states across transformer layers contiguously~\cite{mooncake,superinfer}. The
conventional CloudMatrix384 baseline preserves this bulk-oriented
organization: after a prefix-cache hit, the decode node copies the matched KV
cache from CPU DRAM to NPU HBM using one or a few large SDMA operations. Such
bulk loading matches the throughput-oriented characteristics of SDMA, but it
conflicts with the layer-by-layer execution of LLMs. In particular, the first
transformer layer cannot begin until the KV cache for all layers has arrived,
placing the loading of later-layer KV states unnecessarily on its critical
KV-cache transfer path.

A natural alternative is to load KV cache layer by layer. Once the first
layer's KV states arrive, its computation can start while later layers are
still being transferred, exposing communication--computation overlap. However,
this organization changes one large transfer into many small ones. For
Qwen3-32B with eight-way tensor parallelism, a 3,840-token cached prefix
contains 480\,MiB of KV data across the decode instance. Layer-wise retrieval
creates $8 \times 64 = 512$ rank-layer transfer groups over 64 layers, each assembled from
logically independent 16\,KiB K/V slices whose addresses need not be
contiguous. At this granularity, SDMA's fixed runtime, driver, and task-launch
costs are repeatedly paid and can dominate the useful data movement. Indeed,
replacing bulk loading with naive layer-wise SDMA increases P50 warm-start
TTFT from 157.0\,ms to 192.8\,ms, despite making the first layer's data available
earlier.

These observations expose a fundamental dilemma. Bulk loading amortizes SDMA
startup overhead and achieves high transfer throughput, but prevents the model
from consuming KV cache layer by layer. Layer-wise loading removes the
all-layer barrier, but requires a low-overhead mechanism for many small,
logically independent transfers. Resolving this dilemma requires three
capabilities: layer-aware KV-cache organization, a low-overhead transfer path that replaces SDMA for fine-grained local H2D transfers, and a layer-wise
pipeline that overlaps KV-cache loading with model computation. We use load/store instructions on the NPU's AIV compute cores to move small messages
faster without invoking SDMA. We also select the AIV block count to balance
transfer speed against contention with model computation for the NPU's vector
cores. Within this AIV path,
lightweight intra-layer fusion further amortizes kernel-launch overhead.
Section~\ref{sec:design} describes how our design provides these capabilities.

\section{Design}
\label{sec:design}

In this section, we first examine whether AIV provides a low-overhead mechanism for fine-grained local H2D transfers. At the system level, our design combines
\emph{layer-wise KV-cache loading with an AIV load/store path for fine-grained
local H2D transfers}, enabling early layer availability and
communication--computation overlapping. 



\subsection{Overview}
\label{sec:design-overview}

Our goal is to deliver the first layer of a reused prefix as early as possible
and hide later-layer loading behind model execution, without changing model
results or the NPU KV-cache layout. Our design
adds three cooperating components to the existing vLLM-Ascend and Mooncake
path.

\begin{itemize}[leftmargin=*,nosep]
  \item \textbf{Layer-Wise KV Manager}
  (\S\ref{sec:layerwise-organization}) groups the matched Store keys and NPU
  KV-cache destinations by layer.
  \item \textbf{AIV Load/Store Transfer}
  (\S\ref{sec:aiv-transfer}) moves each requested layer from CPU memory to NPU
  HBM and fuses eligible small copies into a few AIV kernel launches.
  \item \textbf{Layer Pipeline Coordinator}
  (\S\ref{sec:layer-pipeline}) submits layer requests, waits for the layer that
  the model needs, and prefetches later layers.
\end{itemize}

\noindent\textbf{End-to-end workflow.}
The system handles a prefix-cache hit as follows:
\begin{enumerate}[leftmargin=*,nosep]
  \item Prefix lookup returns the matched token blocks.
  \item The Layer-Wise KV Manager creates an ordered request for each layer.
  Each request contains Store keys and final NPU KV-cache destinations.
  \item The Pipeline Coordinator submits the Layer~0 request.
  \item The AIV transfer engine finds the eligible data in CPU memory and moves it to the
  supplied HBM destinations.
  \item After Layer~0 arrives, the model starts its computation and the
  Coordinator submits the next layer.
  \item Later-layer transfers overlap with preceding-layer computation until
  model execution finishes.
\end{enumerate}

\subsection{Layer-Wise KV Organization}
\label{sec:layerwise-organization}

The Layer-Wise KV Manager takes the token blocks found by prefix lookup and
creates an ordered sequence of layer requests. A layer-$l$ request contains
the Store keys for layer $l$ across all matched token blocks and their
destinations in the instance's paged KV cache. Once this request completes,
the model has all KV data needed to execute layer $l$.

\begin{figure}[t]
  \centering
  \begin{subfigure}[t]{\columnwidth}
    \centering
    \includegraphics[width=\linewidth]{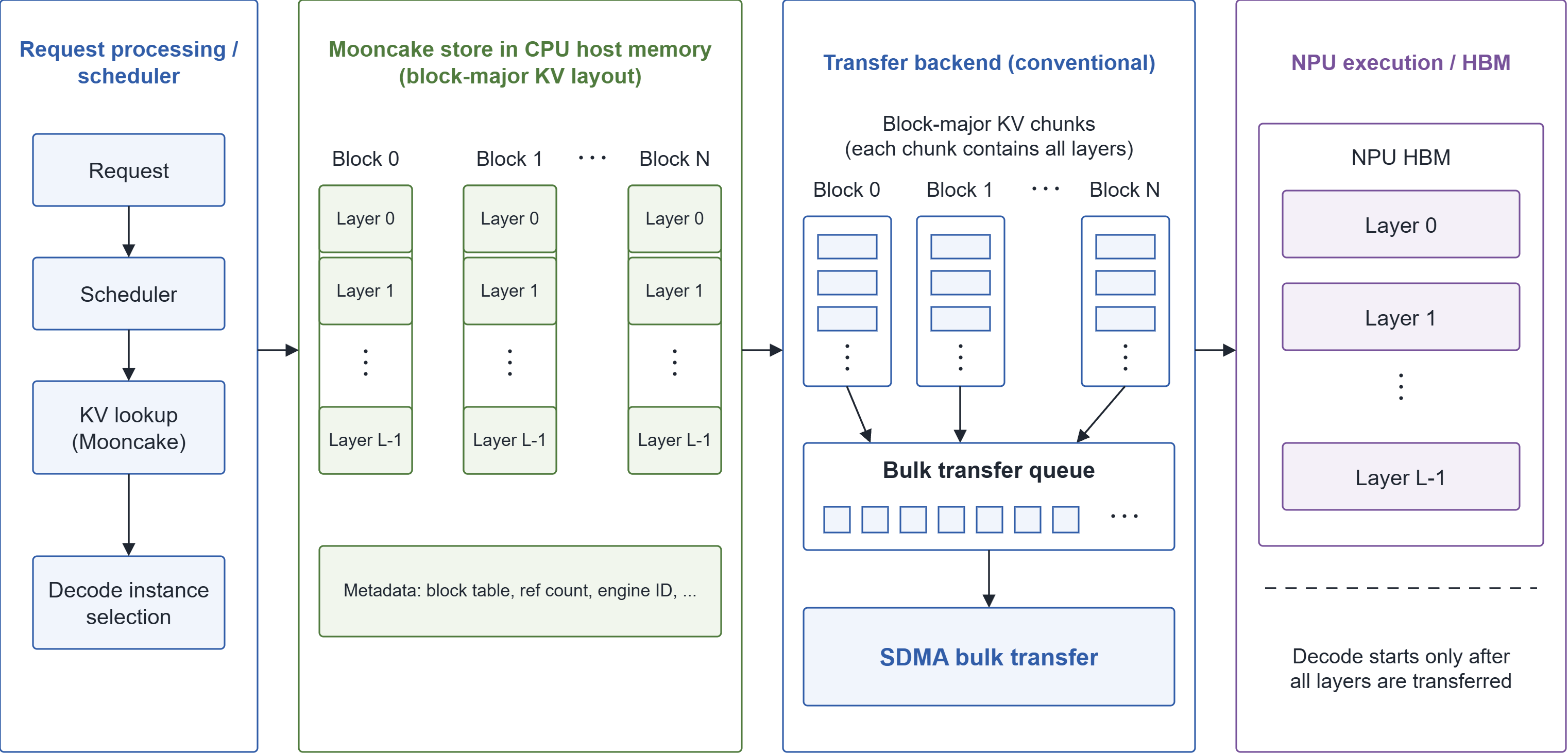}
    \caption{Conventional block-major organization.}
    \label{fig:block-major}
  \end{subfigure}
  \begin{subfigure}[t]{\columnwidth}
    \centering
    \includegraphics[width=\linewidth]{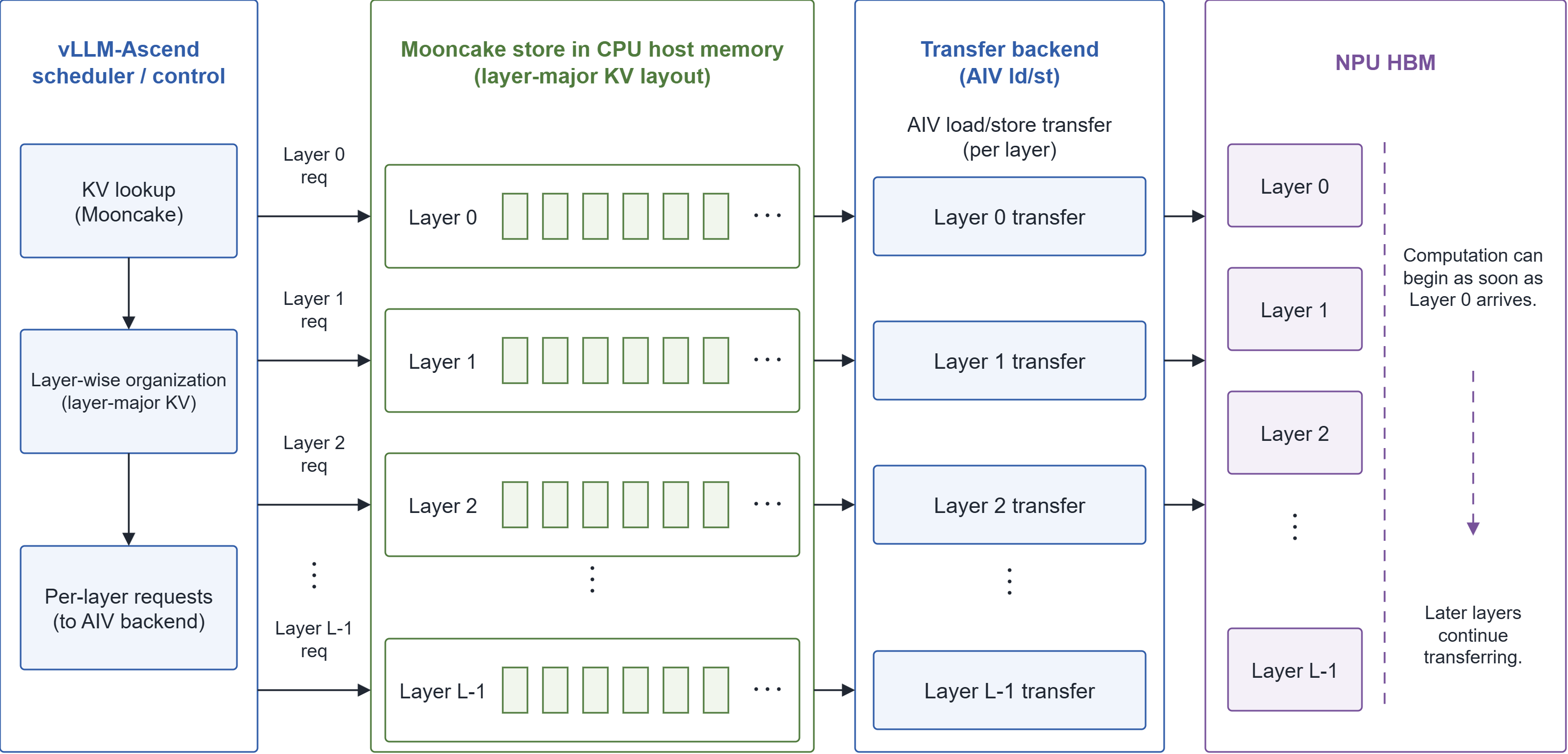}
    \caption{Our layer-major organization.}
    \label{fig:layer-major}
  \end{subfigure}
  \caption{Block-major bulk transfer (a) waits for the complete cache, whereas
  layer-major AIV transfer (b) starts computation after Layer~0 is fetched and overlaps
  later-layer loading.}
  \Description{The block-major organization groups all layers by token block
  and completes a bulk SDMA transfer before computation. The layer-major
  organization transfers one layer at a time with AIV and starts computation
  when Layer 0 arrives.}
  \label{fig:kv-organization}
\end{figure}

Figure~\ref{fig:kv-organization} contrasts these layer requests with the
conventional all-layer transfer. The conventional path sends all matched
layers in one request. Our design creates one request per layer, so Layer~0
can finish without waiting for later layers.

Prefix lookup runs once for each cache hit. The Manager applies the same result
to every transformer layer and orders the requests as Layer~0, Layer~1, and so
on. It derives the destination of each request from the matched block IDs and
the paged KV cache. The Pipeline Coordinator decides when to submit these
requests, and the transfer engine performs the corresponding data movement
(\S\ref{sec:layer-pipeline}).

\subsection{AIV Load/Store Transfer}
\label{sec:aiv-transfer}

\begin{figure}[t]
  \centering
  \includegraphics[width=\columnwidth]{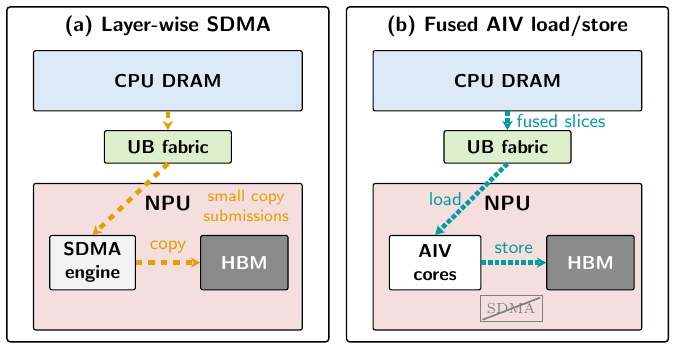}
  \caption{Local H2D paths. SDMA submits KV cache slices through the DMA engine; AIV
  load/store reads mapped CPU memory and writes directly to NPU HBM.}
  \Description{The SDMA path moves CPU data to HBM through the SDMA engine,
  while the AIV path uses AIV cores to load CPU data and store it into HBM.}
  \label{fig:sdma-aiv-h2d}
\end{figure}

The transfer engine receives the Store keys and HBM destinations of one layer.
It finds the CPU-resident data and builds the small copies needed for that
layer. Eligible local H2D copies use AIV load/store instead of SDMA to read mapped CPU memory
and write the data to NPU HBM. 
Figure~\ref{fig:sdma-aiv-h2d} compares the two paths.

\begin{figure}[H]
  \centering
  \begin{subfigure}[t]{0.49\linewidth}
    \centering
    \includegraphics[width=\linewidth]{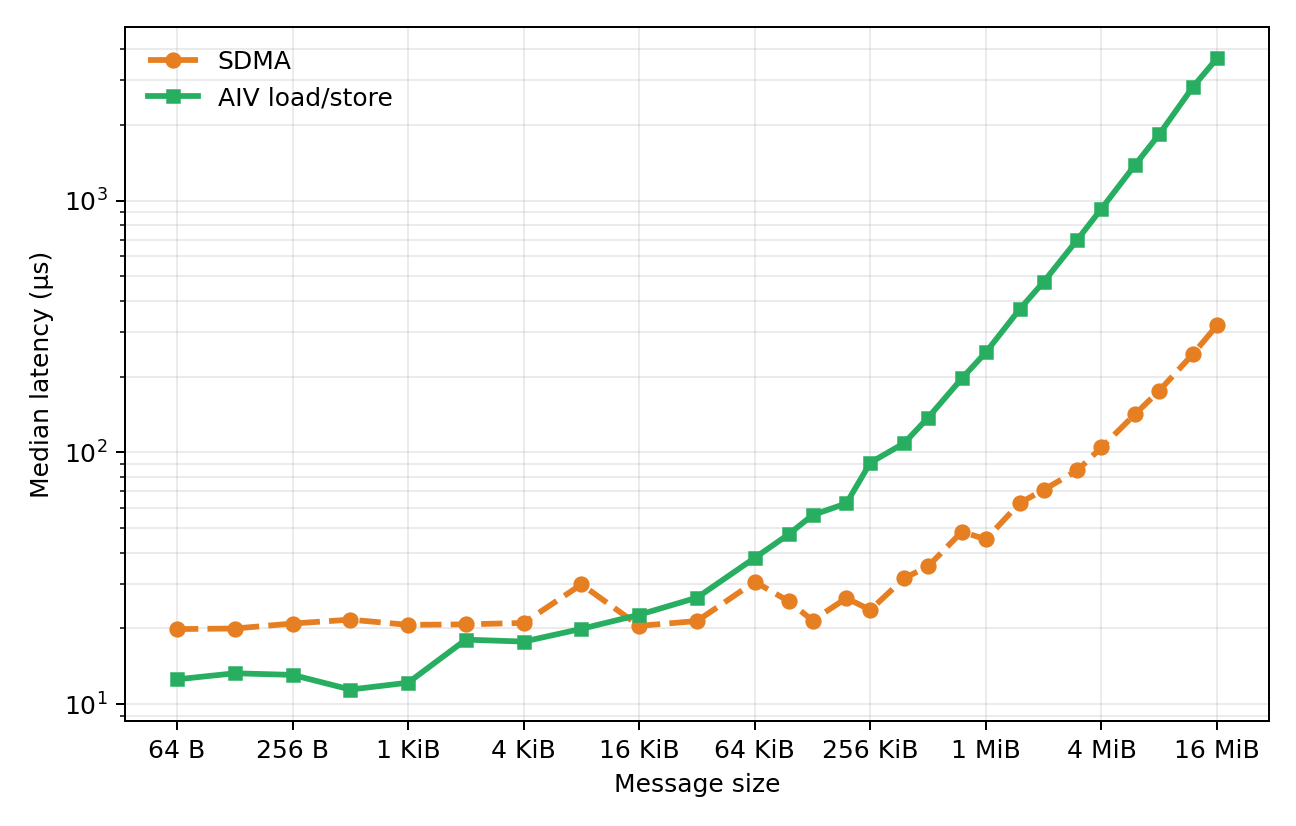}
    \caption{One message.}
    \label{fig:aiv-single-message}
  \end{subfigure}
  \hfill
  \begin{subfigure}[t]{0.49\linewidth}
    \centering
    \includegraphics[width=\linewidth]{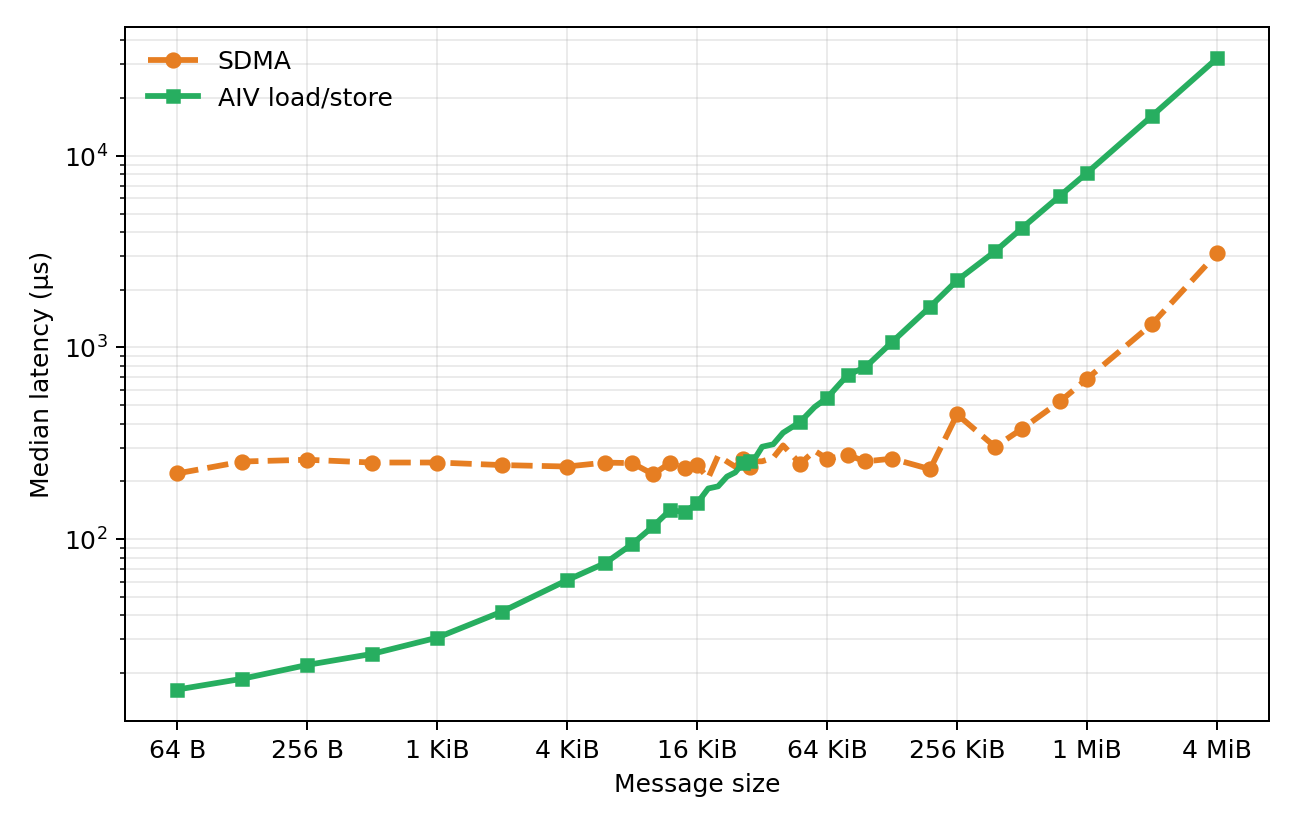}
    \caption{36 messages.}
    \label{fig:aiv-batched-message}
  \end{subfigure}
  \caption{Transfer latency versus message size for (a) one message and (b) 36
  messages. AIV reports the latency-best block count in each isolated sweep.}
  \Description{Two log-scale plots compare SDMA and AIV transfer latency over
  message size for one message and for 36 messages. AIV is faster for small
  messages and crosses SDMA at larger sizes.}
  \label{fig:aiv-design-basis}
\end{figure}

\noindent\textbf{Intra-layer fused transfer.}
However, launching one kernel for
every small transfer would introduce repeated launch overhead and, as
Figure~\ref{fig:aiv-single-message} shows, would not benefit the 16\,KiB
Qwen3-32B slices. The AIV backend therefore collects the compatible small
copies of one layer into a batch. One AIV kernel launch processes multiple
logical copies, so they share one launch cost. 
The backend marks a layer as ready once all of its K/V slices have been copied to HBM.
The Pipeline Coordinator thus waits once per layer rather than once per KV
slice.

\noindent\textbf{Contention-aware block budget.}
Each launch uses a limited number of AIV execution blocks. Adding blocks first
makes the copy faster, but brings little benefit once the CPU-to-HBM path
reaches its bandwidth limit. It also leaves fewer AIV resources for model
execution. The isolated 16\,KiB tests in Figure~\ref{fig:aiv-design-basis} use
48 blocks for the lowest copy latency, while the end-to-end Qwen3-32B test may use
24 blocks per launch. We use the smallest block count that can hide most of the
next-layer transfer behind current-layer computation. The byte limit controls
how long one launch runs, and the block limit controls how many AIV resources
it uses.

\subsection{Layer Pipeline Coordinator}
\label{sec:layer-pipeline}

The Pipeline Coordinator decides when to submit each layer's KV-cache
transfer. It keeps the layer requests in order and limits how many future
layers can be in flight. Before model execution starts, the Coordinator
submits Layer~0 and fills the rest of this prefetch window in layer order.

Before the model executes layer $l$, the Coordinator checks whether that layer
has arrived for every cache-hit request in the model batch. If all required
data is ready, the model starts the layer immediately. Otherwise, it waits
only for the unfinished transfer of layer $l$. When the transfer finishes, the
Coordinator submits the next waiting layer and starts computation of layer
$l$.

With a one-layer window, the order is: submit Layer~0; wait for Layer~0; submit
Layer~1 and compute Layer~0; then submit Layer~2 and compute Layer~1. A larger
window allows more future layers in flight, but it still advances only after
an earlier layer becomes ready. The model therefore runs
\emph{Load $L_{l+1}$ $\parallel$ Compute $L_l$}, as shown in
Figure~\ref{fig:layerwise-aiv-overview}. It waits only when the next-layer copy
has not finished in time.

The model starts layer $l$ only after all KV-cache slices required by that
layer have arrived.
Section~\ref{sec:implementation} gives the implementation details.

\section{Implementation}
\label{sec:implementation}

We implement our design with CANN 9.1.0, Mooncake 0.3.8.post1,
vLLM 0.19.1, and vLLM-Ascend 0.19.1rc1. We extend the vLLM-Ascend Store
connector to handle layer-wise loading and add mapped host buffers and an AIV
transfer path to Mooncake. The end-to-end experiments use a single TP8 serving
instance for both offload and reload of the prefix KV cache.

\noindent\textbf{Local KV offload and host mapping.}
Each TP rank uses its own CPU-resident Mooncake Store segment as the preferred
destination for writes. An untimed request with a cold prefix populates the
Store. As the model computes the prefix, each rank saves its K/V pages layer by
layer from HBM to its local Store segment. The save path copies the native INT8
pages without requantizing them. Once the Store writes complete, the harness
disables offload and overwrites the HBM KV buffers before each timed request.
A subsequent prefix hit therefore reloads the saved pages from host memory on
the same instance.

Mooncake allocates aligned, pinned Store buffers with
\texttt{aclrtMallocHostWithCfg} and maps them into the device address space with
\texttt{aclrtHostRegister}. To request matching host and device virtual
addresses, Mooncake sets \texttt{ACL\_RT\_MEM\_ATTR\_VA\_FLAG} to~1 at
allocation~\cite{cann_host_mapping}. It checks that the addresses match after
registration so the AIV kernel can use the source address recorded in the
Store metadata. Both SDMA and AIV read from the mapped Store buffers.

\noindent\textbf{Layer-wise requests and scheduling.}
At initialization, each rank's KV worker registers its HBM KV buffers with
Mooncake and records the base address and block size of each tensor. On a
prefix hit, the worker uses the matched block keys to construct a list of Store
keys for each layer. It uses the assigned paged-cache block IDs to calculate
the final HBM destinations for the associated K/V slices. A background thread
issues a multi-buffer get for each layer and records completion by request ID
and layer index once the get returns.

A generator connects the transfer queue to vLLM-Ascend's per-layer model
hooks. It fills a configurable prefetch window, which defaults to one layer.
Before computing layer $l$, the hook waits for the completion record for that
request and layer. The generator then submits the next queued layer before
returning control to the model, allowing that transfer to run alongside
computation of layer $l$.

\noindent\textbf{AIV local H2D backend.}
Mooncake dispatches these local reads through \texttt{localCopy()}. The AIV
backend groups eligible aligned slices of equal length with regular source and
destination strides. A kernel launch can process one group or fuse two
compatible groups from the same layer. The kernels distribute 64-byte copy
units across AIV blocks and write directly to the HBM addresses supplied by the
KV worker.

The launch wrapper limits the bytes and the number of AIV blocks per launch.
Larger groups are split across launches on the transport's ACL stream.
Copies outside the AIV path's mapping and alignment requirements use Mooncake's
SDMA path. The layer read completes after all its K/V slices reach HBM.

\FloatBarrier

\section{Evaluation}
\label{sec:evaluation}

All experiments run within a Huawei CloudMatrix384 scale-up domain. For the end-to-end TTFT evaluation, a single Qwen3-32B instance runs on eight Ascend NPU dies with eight-way tensor parallelism (TP8) and reuses the prefix KV cached in host memory.

\noindent\textbf{Baselines.}
We compare conventional \emph{Bulk SDMA}, which loads the all-layer cache
before decode; \emph{Layer-wise SDMA}, which uses our layer-wise organization
and schedule but retains SDMA; and our complete design with the \emph{AIV load/store
H2D path}. The model, request, cached bytes, and NPU HBM destinations remain
unchanged.

\subsection{Benchmark Bandwidth}
\label{sec:eval-bandwidth}

CloudMatrix384 uses a dual-die Ascend 910C package. Our work reports per-die
unidirectional intra-node bandwidths of 167\,GB/s for NPU--NPU reads and
137\,GB/s for writes~\cite{cloudmatrix}. The corresponding NPU--CPU values are
151 and 110\,GB/s, respectively.

\begin{figure}[H]
  \centering
  \includegraphics[width=\columnwidth]{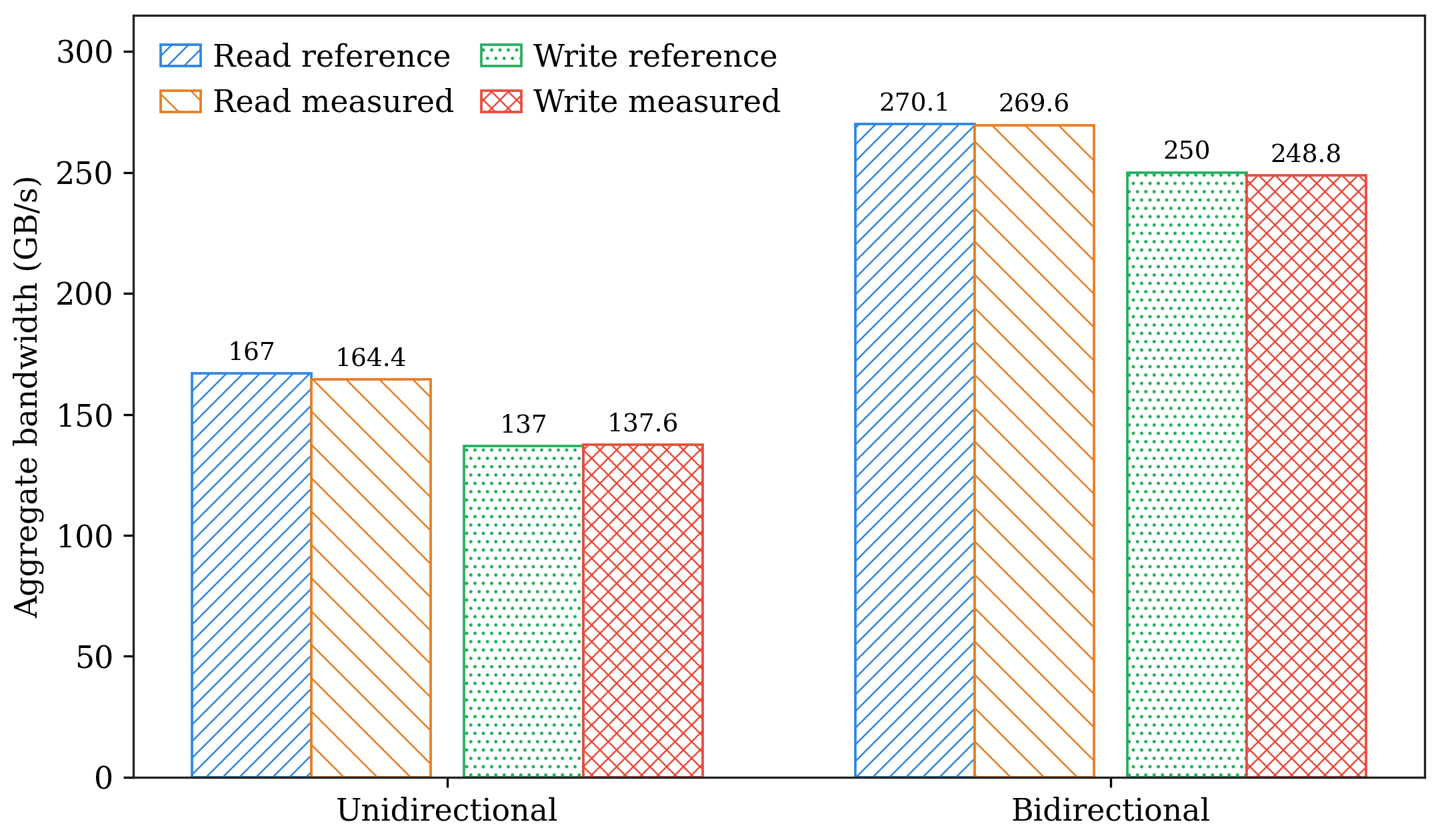}
  \caption{Measured NPU--NPU bandwidth compared with official reports.}
  \Description{Grouped bars compare reported and measured read and write
  bandwidth for unidirectional and bidirectional NPU communication.}
  \label{fig:eval-bandwidth-validation}
\end{figure}

Our NPU--NPU experiment transfers data between two NPU dies on different
packages in the same node, so Figure~\ref{fig:eval-bandwidth-validation}
compares its unidirectional results with the paper's intra-node values. We
measure 164.4\,GB/s for reads
and 137.6\,GB/s for writes, which differ from 167 and 137\,GB/s by 1.6\% and
0.4\%, respectively. We also obtain aggregate bidirectional bandwidths of
269.6 and 248.8\,GB/s in the read and write modes; these differ from the
official report values of 270.1 and 250.0\,GB/s by 0.2\% and 0.5\%,
respectively~\cite{ascenddmi}. These results confirm that our setup reaches
the expected large-transfer bandwidth before we study fine-grained transfers.

\subsection{SDMA Port Imbalance}
\label{sec:eval-port-imbalance}

\begin{figure}[H]
  \centering
  \begin{subfigure}[t]{0.49\linewidth}
    \centering
    \includegraphics[width=\linewidth]{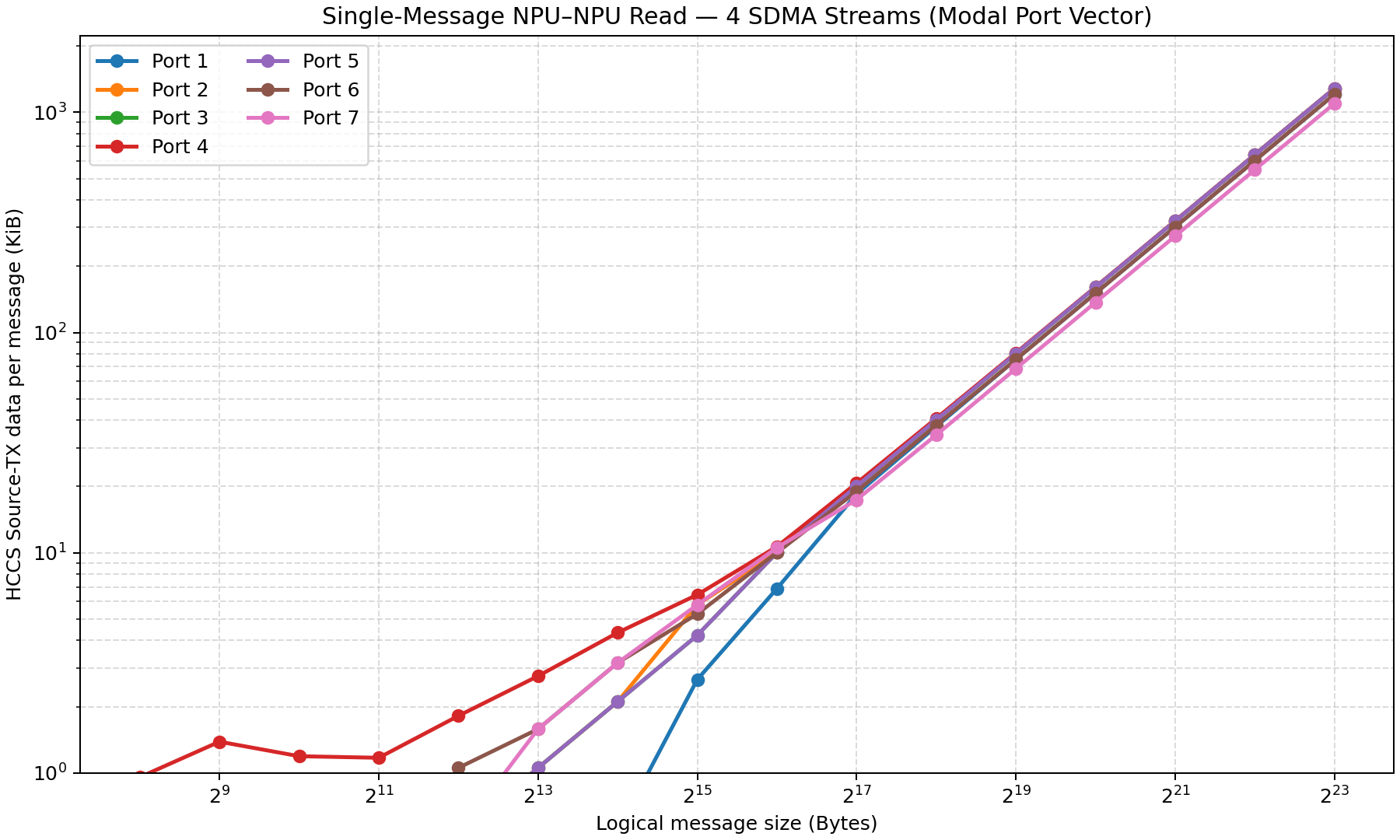}
    \caption{Traffic on seven UB ports.}
    \label{fig:eval-port-distribution}
  \end{subfigure}
  \hfill
  \begin{subfigure}[t]{0.49\linewidth}
    \centering
    \includegraphics[width=\linewidth]{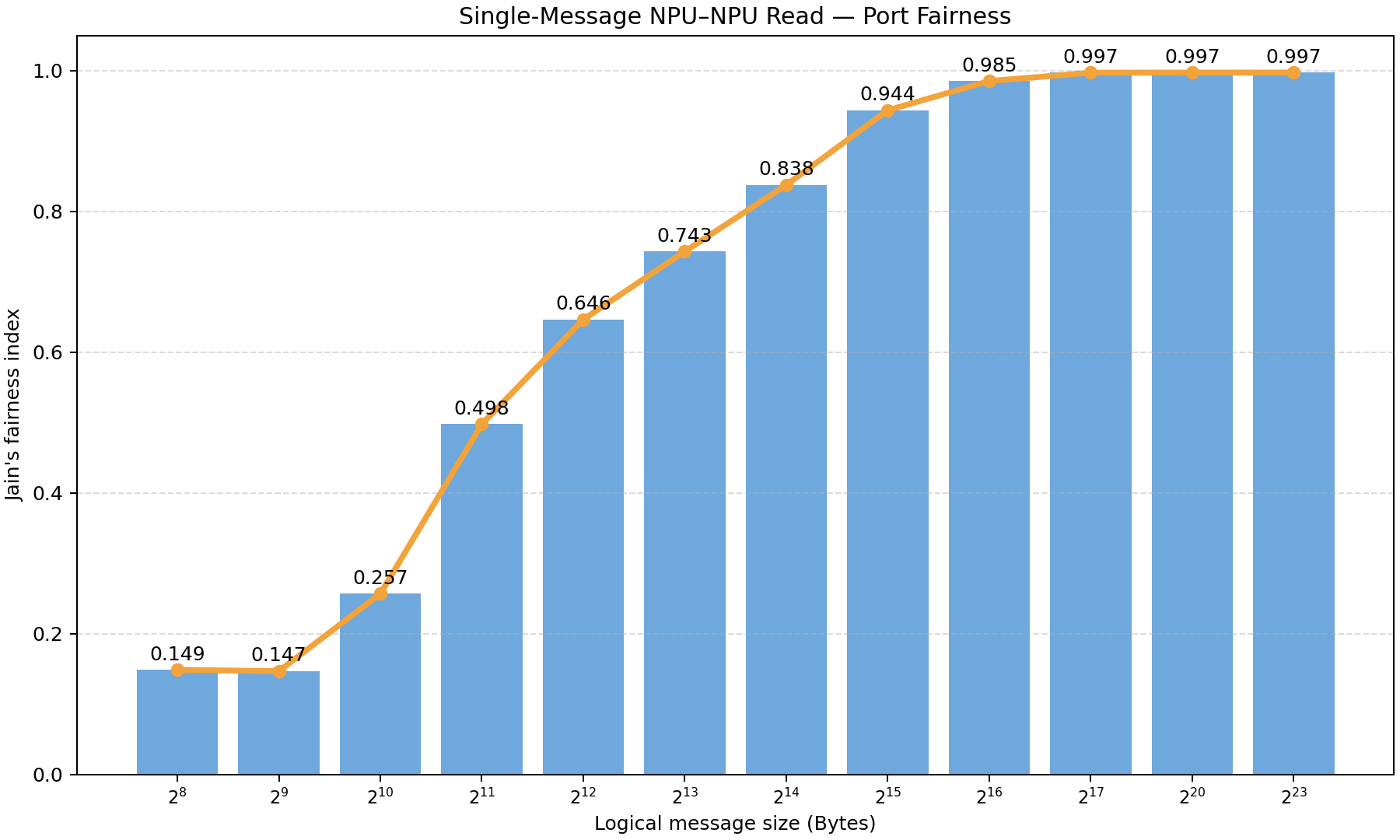}
    \caption{Jain's fairness index.}
    \label{fig:eval-port-fairness}
  \end{subfigure}
  \caption{SDMA port behavior for one logical NPU--NPU read split over four
  streams. Larger messages use the UB fabric more evenly.}
  \Description{The left plot shows traffic across seven UB ports as message
  size increases. The right plot shows the corresponding Jain fairness index,
  which approaches one for larger messages.}
  \label{fig:eval-port-behavior}
\end{figure}

Peak bandwidth does not describe how a small SDMA request is distributed over
the fabric. We therefore split one logical NPU--NPU read over
four SDMA streams and collect the seven source-port counters over 20 trials per
message size. We select the modal port vector at each size to exclude sampling
windows that do not fully contain the transfer. As
Figure~\ref{fig:eval-port-behavior}(a) shows, small requests concentrate most
traffic on only a few ports; additional ports become active as the message
grows. Jain's fairness index~\cite{jain_fairness}, shown in
Figure~\ref{fig:eval-port-behavior}(b), is approximately 0.15 for the smallest
messages, reaches 0.985 at 64\,KiB, and approaches 0.997 for larger requests.

The port experiment is a diagnostic of SDMA/UB scheduling, not a substitute
for the CPU--NPU latency measurements in Figure~\ref{fig:aiv-design-basis} of
Section~\ref{sec:eval-fine-grained-h2d}.
Together, the results explain why SDMA can reach high aggregate bandwidth for
large transfers while still paying substantial submission and startup cost
for a layer composed of many small slices.

\subsection{H2D Transfer Latency Comparison}
\label{sec:eval-fine-grained-h2d}

We compare local CPU-DRAM-to-NPU-HBM completion latency for one logical message
and for 36 logical messages. For every message size, we sweep
\texttt{blockDim} over \{1, 2, 4, 8, 16, 24, 32, 48\} for one message and
\{18, 24, 32, 36, 40, 44, 48\} for 36 messages. Each point reports the block
count with the lowest median latency rather than using one fixed count for all
message sizes.

For a single message, AIV is faster from 64\,B through 8\,KiB and achieves a
peak speedup of 1.9$\times$. At the 16\,KiB slice size used by Qwen3-32B,
however, launching one AIV kernel per slice is slightly slower than issuing one
SDMA copy (22.68 versus 20.49\,$\mu$s). Replacing SDMA calls one for one is
therefore insufficient.

The result changes when the transfer layer fuses multiple messages into one
AIV launch. In the 36-message experiment, SDMA issues 36 copies over four
streams, whereas AIV describes all 36 logical messages to one kernel launch.
At 16\,KiB per message, AIV takes 154.05\,$\mu$s, compared with
242.56\,$\mu$s for SDMA, a 1.57$\times$ speedup. It remains faster through
26\,KiB per message, crosses SDMA near 28\,KiB, and achieves a peak speedup of
13.6$\times$. These results show that AIV load/store provides a low-overhead
path for fine-grained H2D transfers when launch overhead is amortized within a
batch.

\subsection{Mooncake Transfer-Stack Performance}
\label{sec:eval-transfer-stack}

We next retain Mooncake's complete local-copy path and change only its H2D
backend, enabling our AIV load/store fast path for eligible local H2D slices. Each layer transfers
$64 \times 16\,\mathrm{KiB}=1\,\mathrm{MiB}$
per TP rank. One run covers 64 layers and therefore transfers 64\,MiB per TP
rank. This measurement includes Mooncake's API,
slice metadata processing, local-copy dispatch, backend execution, and
completion.

\begin{figure}[H]
  \centering
  \includegraphics[width=\columnwidth]{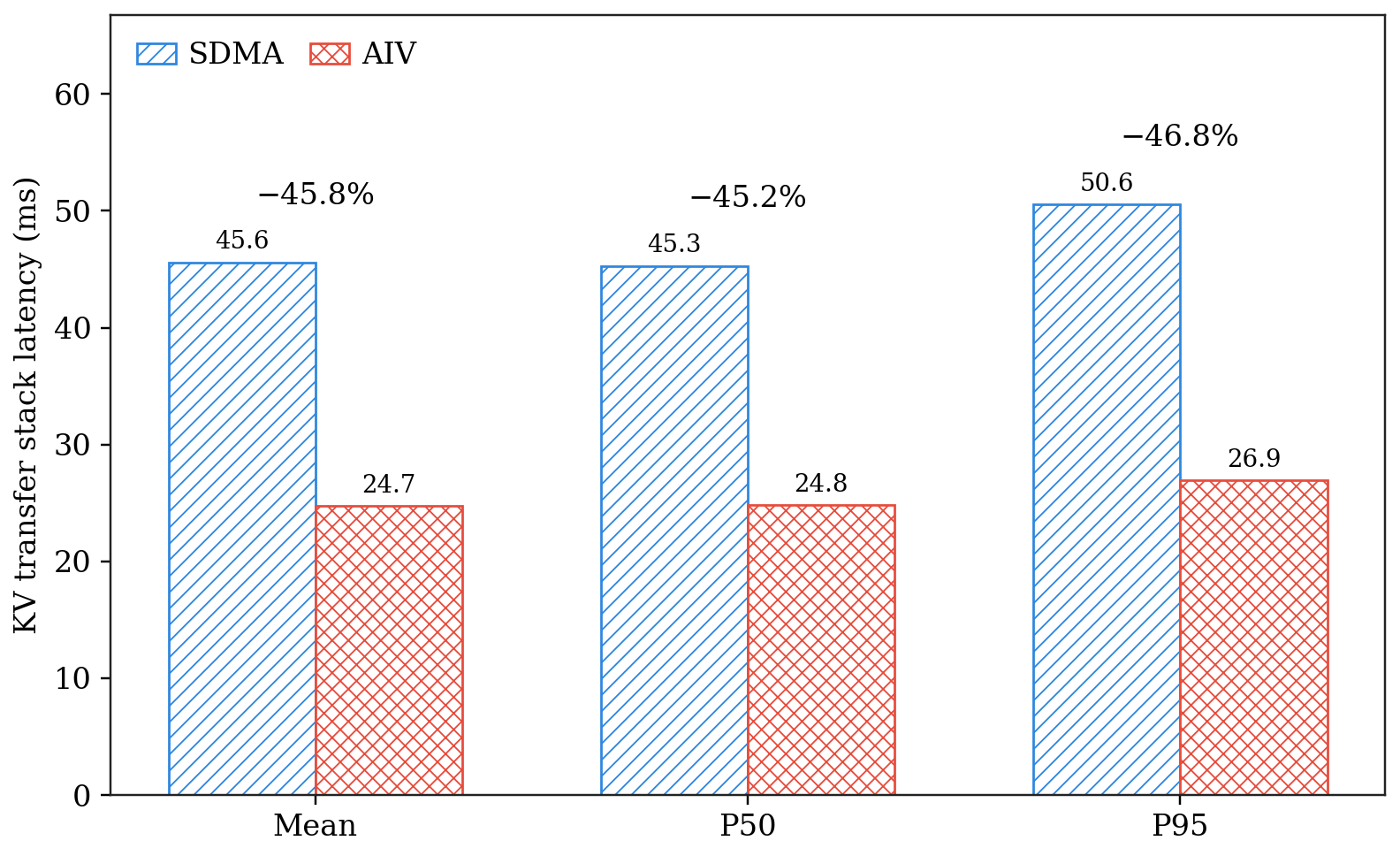}
  \caption{Mooncake local H2D transfer-stack latency for 64 layers of 64
  16\,KiB messages per TP rank. Lower is better.}
  \Description{Bars compare mean, median, and 95th-percentile Mooncake H2D
  latency using SDMA and AIV. AIV is lower for all three statistics.}
  \label{fig:eval-mooncake-transfer}
\end{figure}

As shown in Figure~\ref{fig:eval-mooncake-transfer}, Mooncake's original SDMA backend requires
45.303\,ms at P50 and 50.590\,ms at P95. The AIV load/store path reduces these values to
24.837 and 26.935\,ms, improvements of 45.2\% and 46.8\%, respectively. Its
mean latency similarly decreases from 45.600 to 24.725\,ms. The P95 result
shows that the AIV backend improves the tail as well as the median after
integration with Mooncake. These transfer-stack numbers do not map directly to TTFT,
which also includes lookup, scheduling, model execution, and transfer time
hidden by the layer pipeline.

\subsection{End-to-End TTFT}
\label{sec:eval-ttft}

The serving workload uses Qwen3-32B~\cite{qwen3} with an INT8 C8 KV cache and TP8.
A 3,840-token prefix contains 30 blocks and moves 480\,MiB across 64 layers. Each rank-layer batch contains 60 16\,KiB K/V slices.
For this experiment, we issue 12 warm-start cache-hit
requests and report P50 TTFT.

\begin{figure}[H]
  \centering
  \includegraphics[width=\columnwidth]{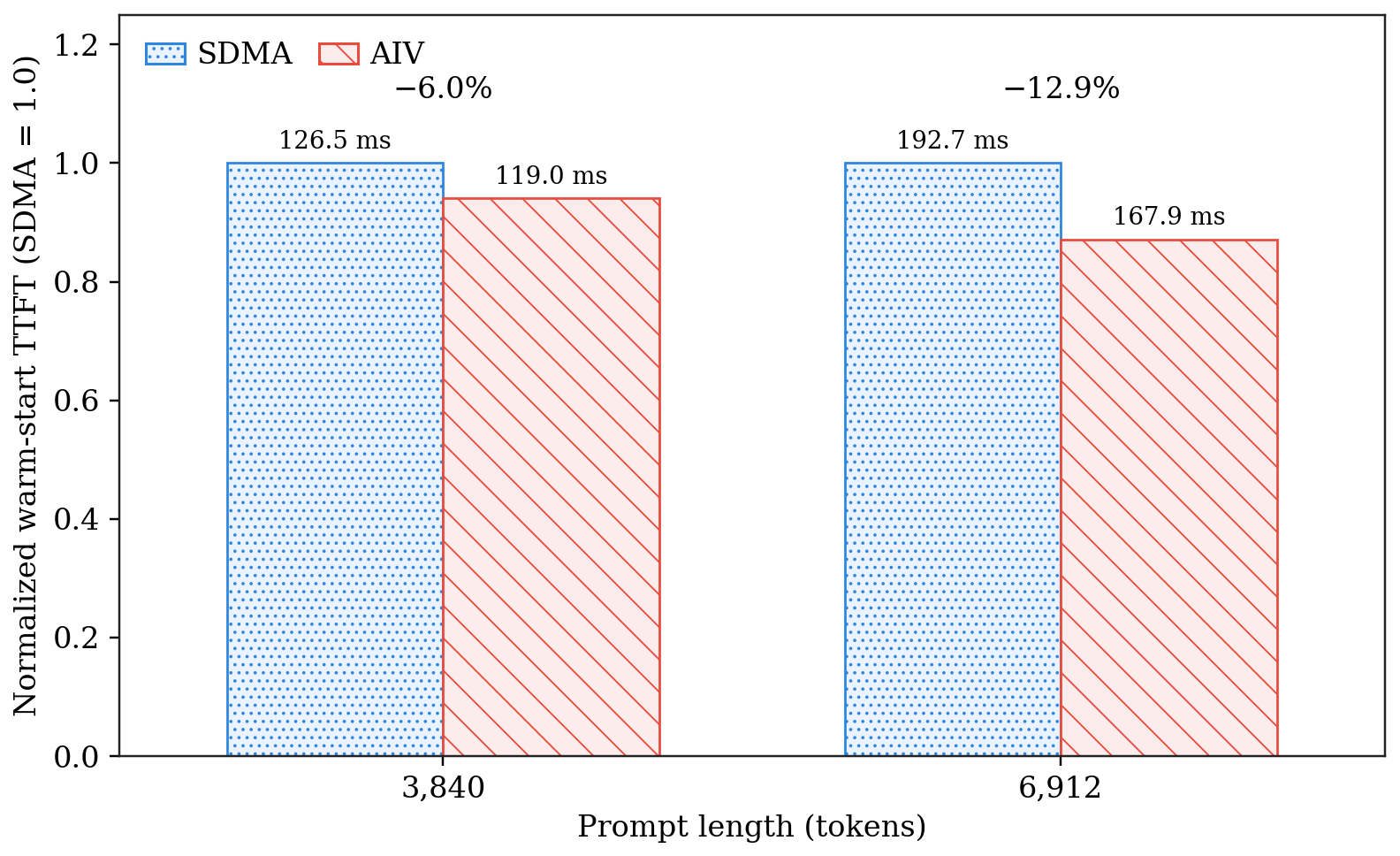}
  \caption{Warm-start TTFT for Qwen3-32B. Values shown above the bars
  are absolute latency.}
  \Description{Bars compare warm-start TTFT for layer-wise SDMA and the AIV
  design at 2,377 tokens, and for bulk SDMA, layer-wise SDMA, and the AIV
  design at 3,840 tokens.}
  \label{fig:eval-qwen-ttft}
\end{figure}

Figure~\ref{fig:eval-qwen-ttft} reports warm-start TTFT for a single TP8 Qwen3-32B instance on CloudMatrix384, with the prefix KV cache already resident in host memory. We compare layer-wise forced \texttt{aclrtMemcpyAsync} SDMA in Mooncake 0.3.8.post1 with layer-wise AIV ld/st. Both paths use the same INT8 KV cache and layer-wise prefetch schedule. Over 12 paired rounds per prompt length with detailed logging disabled, AIV ld/st reduces median TTFT from 126.54 ms to 118.99 ms at 3,840 tokens (5.96\%) and from 192.75 ms to 167.88 ms at 6,912 tokens (12.90\%). 

With 128-token cache blocks, a test request reuses 30 complete blocks
covering a 3,840-token prefix and computes the remaining 128 tokens.
Each rank-layer transfer contains 60 K/V slices of 16\,KiB each, and
both paths reload 480\,MiB of INT8 KV. Layer-wise AIV ld/st reduces P50
TTFT from 388.87\,ms with bulk SDMA to 369.09\,ms, a 5.09\% reduction.

For the 3,840-token full-block hit, bulk SDMA takes 113.19\,ms at
P50. Switching to layer-wise SDMA increases P50 TTFT to 126.54\,ms
(11.8\%). With the same layer-wise schedule, AIV copies the 60 slices in one kernel launch
per rank and layer, lowering P50 TTFT to 118.99\,ms (5.96\% below
layer-wise SDMA).

At 6,912 tokens, each rank-layer transfer grows to 108 slices, and the
request reloads 864\,MiB of INT8 KV. SDMA therefore submits additional
copies per rank and layer, while AIV still uses one kernel launch.
Replacing layer-wise SDMA with
layer-wise AIV reduces P50 TTFT by 12.90\%,
narrowing the gap to the baseline.

For the same 6,912-token full-block hit, we fuse the KV transfers for all 64 layers into one AIV kernel launch per rank. Each layer becomes available as soon as its transfer completes. In 12 paired rounds, cross-layer AIV reduces P50 TTFT from 159.77 ms to 141.53 ms, saving 18.24 ms (11.42\%).

Both full-block-hit requests reload KV for all 512 rank-layer groups.
Each comparison uses P50 TTFT over 12 paired rounds with detailed logging disabled. For every tested prompt, the generated text was identical with and without prefix caching.

\section{Conclusion}
\label{sec:conclusion}

We propose layer-first prefix KV-cache loading for LLM
serving and optimize Mooncake's local H2D path with AIV load/store for the fine-grained transfers 
on Huawei CloudMatrix384.
The design starts computation after each layer arrives and overlaps later-layer
loading with computation. It reduces Mooncake's P50 H2D
transfer latency by 45.2\% and reduces P50 warm-start TTFT for Qwen3-32B with a
6,912-token prefix by 11.4\% over Bulk SDMA and 12.9\% over Layer-wise SDMA.

\bibliographystyle{ACM-Reference-Format}
\bibliography{reference}

\end{document}